\documentclass{aa}

\usepackage{graphicx}
\usepackage{amsmath}
\usepackage{xcolor}
\usepackage{Abbrev}
\usepackage[varg]{txfonts}
\usepackage[hidelinks]{hyperref}
\usepackage[none]{hyphenat}

\newcommand{\be}{\begin{equation}}
\newcommand{\ee}{\end{equation}}

\newcommand{\sidm}{\sigma_{\rm DM}/m}
\newcommand{\cpg}{\,cm$^2$\,g$^{-1}$}
\newcommand{\sidmvalue}{$\sigma_{\rm DM}/m=1.36_{-0.86}^{+2.87}$\,cm$^2$\,g$^{-1}$}
\newcommand{\nsigma}{1.7}
\newcommand{\discrep}{$>95$\%~}
\begin{document}

\title{A deep learning measurement of self-interacting dark matter in the massive galaxy cluster A2744}

\titlerunning{Deep learning measurement of SIDM in A2744}
\authorrunning{D. Harvey et al.}

\author{David Harvey\inst{1}\thanks{\email{david.harvey@epfl.ch}}
        \and Ismail Nejjar\inst{2}
        \and Ethan Tregidga\inst{1}
        \and Felix Vecchi\inst{1}
        \and Matthieu Schaller\inst{3}
        \and Joop Schaye\inst{3}
        \and Olga Fink\inst{2}
        }

\institute{
Laboratoire d'Astrophysique, EPFL, Observatoire de Sauverny, Chemin des Mailettes 51, 1290 Versoix, Switzerland
\and Intelligent Maintenance and Operations Systems, EPFL, 1015 Lausanne, Switzerland
\and Leiden Observatory, Leiden University, PO Box 9513, 2300 RA Leiden, The Netherlands
}

\date{Received XXX; accepted YYY}

\abstract
{Dark matter appears to dominate the matter content of the Universe, yet its nature remains unknown. In the absence of a direct particle detection, astrophysical observations provide a powerful avenue to probe non-gravitational interactions, in particular dark matter self-interactions. Galaxy clusters are uniquely suited to this test since they are abundant, massive, and dominated by dark matter. Deep learning has been shown to be five times more sensitive to self-interactions in galaxy clusters than classical approaches; however, this framework was tested on a single simulation suite, raising concerns about its generalisability.}
{We aim to build a deep-learning framework that is robust across independent simulations of collisionless and self-interacting dark matter (SIDM), as well as to observational systematics, and to apply it to James Webb Space Telescope (JWST) weak-lensing observations of the galaxy cluster A2744.}
{We trained a convolutional neural network to classify binned weak-lensing shear maps of galaxy clusters as either collisionless (CDM) or SIDM. We trained on two independent SIDM simulation suites, BAHAMAS-SIDM and DARKSKIES, using conditional domain adversarial adaptation to align their latent representations. The simulations were forward-modelled to the galaxy positions, redshifts, and intrinsic-shape distribution of the UNCOVER weak-lensing catalogue. We compared the observations to four independent suites of CDM simulations (BAHAMAS, DARKSKIES, TNG-Cluster, and FLAMINGO) and inferred a cross-section by interpolating the ensemble output as a function of cross-section.}
{The observations are inconsistent with CDM at \discrep one-tailed confidence (\nsigma$\sigma$). The scatter between the CDM simulation suites is smaller than the cluster-to-cluster scatter, suggesting that cluster-to-cluster variation dominates over differences between simulations. We infer a cross-section of \sidmvalue. Sensitivity maps show that the signal originates from low-convergence regions between and around the merging halos, consistent with dark matter particles scattered during the merger. The result is robust to the galaxy selection, map resolution, merger state, mass, projection depth, source-redshift bias, shape-measurement bias, and cluster-member contamination.}
{The inferred cross-section is consistent with independent astrophysical constraints and supports a velocity-dependent SIDM model. This study is the first application of deep learning to cluster-scale gravitational-lensing observations and establishes a scalable blueprint for the analysis of next-generation space-based datasets.}


\maketitle
\nolinenumbers

\section{Introduction}\label{sec:intro}

Evidence for the existence of a massive, collisionless `cold dark matter' particle that dominates the matter content of the Universe (hereafter CDM) has built over the last century, with the CDM paradigm particularly successful at explaining the large-scale distribution of galaxies in the Universe \citep{millennium,DEScosmolog_y6,DEScosmology}. However, despite this success, CDM does not provide a pathway to understanding its nature, with the particle physics model space remaining largely unconstrained. Moreover, on small scales CDM faces several reported tensions. Simulations have difficulty reproducing the observed diversity of rotation curves of dwarf galaxies \citep{galaxy_diversity}, as well as the suggested anti-correlation between dwarf galaxy central density and pericentre \citep{Kaplinghat2019}. Challenges have also been raised in accounting for the inferred central density of the subhalo in the outskirts of SDSSJ0946+1006 \citep{vegetti_2010,vegetti_2012,overconcentrated_subhalo}. Finally, the recently identified ultra-diffuse galaxies \citep{UDG_AGC_114905}, found across a range of environments and in some cases appearing deficient in dark matter, present further challenges for the standard picture.

One possible solution is that dark matter self-interacts \citep{ObserveSIDM}. Self-interacting dark matter (SIDM) has become increasingly favoured as it provides a natural framework on which to build a particle physics model. Moreover, it fundamentally alters the growth and evolution of astronomical structure \citep{SIDMSim}, enhancing the diversity of dwarf galaxies and providing a physical mechanism for producing the very high central densities inferred from observations \citep{SIDM_diversity,SIDM_diversity_A,SIDM_diversity_B}. However, matching dwarf-scale observations requires a relatively large cross-section, $\mathcal{O}(100$\cpg$)$, which is in tension with constraints on galaxy cluster scales, where limits of $\sidm < 1$\cpg\ have been reported \citep{Sagunski,SIDM_BAHAMAS,Harvey15,bulletcluster,A2744}. Reconciling these results therefore requires a velocity-dependent interaction cross-section \citep{nadler2023}. To test such models robustly, dark matter must be probed across all relevant scales, from dwarf galaxies to galaxy clusters.

Galaxy clusters, like dwarf galaxies, are dominated by dark matter and hence are ideal environments in which to test its nature. Moreover, their large masses distort the curvature of space, enabling gravitational lensing to directly map the distribution of dark matter \citep[e.g.][]{strongweakunited,strongweakunited2}. Methods to constrain SIDM have been limited by the amount of available observational data, with most studies limited to just a handful of clusters. These studies have fitted simple, symmetric models of density profiles to infer properties of the dark matter distribution \citep{impactpars,MERTEN,cannibal,minibullet,Harvey15,Sagunski,Harvey_BCG}, which results in information loss at best and systematic bias at worst. Moreover, methods that use strong gravitational lensing are computationally slow and, in their current state, unsuitable for scaling up to the numbers of clusters expected from surveys such as \textit{Euclid} \citep{EUCLID}.

A recent study showed that deep learning can mitigate both information loss and computational limitations \citep[][hereafter H24]{darkcnn}. However, since it was trained and tested solely on a single suite of simulations \citep{BAHAMAS,RobertsonBAHAMAS}, it was not shown to generalise: choices of numerical resolution, model calibration, and other modelling assumptions could alter the dark matter distribution to produce different, equally consistent versions of SIDM. If we are to make robust inferences on the nature of dark matter, the algorithm presented in H24 must be consistent across different simulation suites of SIDM and CDM.

In this article we extend H24 in four key ways. First, we train using two independent suites of SIDM simulations. Second, we bridge the domain gap that exists between different simulations of SIDM with domain adaptation, to ensure our model returns consistent estimates. Third, we apply the algorithm for the first time to weak gravitational lensing observations of the galaxy cluster Abell 2744 (A2744) from the James Webb Space Telescope (JWST). Finally, we compare the observed data to four independent suites of collisionless dark matter simulations.

The paper is organised as follows. In Sect.~\ref{sec:data} we describe the JWST observations of A2744 and the measurement of the weak-lensing shear. In Sect.~\ref{sec:sims} we present the simulations and how we forward-model them to mimic the observations. In Sect.~\ref{sec:method} we describe the deep-learning framework, the estimation of uncertainties, and how we infer a cross-section. We present our results in Sect.~\ref{sec:results}, test their sensitivity to systematic errors in Sect.~\ref{sec:sys}, and conclude in Sect.~\ref{sec:conclusions}.

\section{Observations of A2744}\label{sec:data}

A2744 is a massive galaxy cluster at $z=0.305$ that has been extensively studied \citep{allen1998,A2744,Merten_clash,A2744_HFF,a2744_bergamini,Mahler_A2744,GRALE_A2744,A2744_medezinski,uncovers_pyrrg} and has been considered an ideal test bed to study the nature of dark matter owing to its prevalent gravitational lensing features \citep{Harvey15,A2744_HFF}. It was selected as part of the UNCOVER Treasury programme and consists of 29.2\,arcmin$^2$ of mosaicked imaging in seven bands, of which only two, F115W and F150W, are suitable for weak gravitational lensing. We use the weak gravitational lensing pipeline from \citet{uncovers_pyrrg} combined with the photometric redshift catalogue from \cite{uncovers_dr4} to measure the subtle signal of gravitational shear of background galaxies in the A2744 field.

\subsection{Gravitational shear estimation}\label{sec:shear}

To measure the weak gravitational lensing signal from the UNCOVER data we use the publicly available {\tt pyRRG}\footnote{\url{https://github.com/davidharvey1986/pyRRG}} code. We measure the galaxy shapes independently in the F115W and F150W bands and then combine them to create a final catalogue. Where measurements exist in both bands we take the average value. Following the exhaustive tests in \citet{jwst_web_mass_map} and \citet{uncovers_pyrrg}, we adopt WebbPSF \citep{webbpsf} to model the point spread function (PSF) in each individual pointing and combine them for a final drizzled PSF. We show the distribution of measured ellipticities of all galaxies in the first panel of Fig.~\ref{fig:intrinsic_ell}. We remove all galaxies within three times the full width at half maximum of each other to prevent blending, mask all saturated stars in the image and then conservatively cut all galaxies with a photometric redshift $z<0.45$, corresponding to three times the photometric redshift error above the cluster redshift of $z=0.305$ \citep{uncovers_dr4}. For those galaxies that do not have a redshift, we assign the average redshift weighted by $1/\Sigma_{\rm crit}$ (Eq.~\ref{eqn:critical_kappa}) of $z_s=2.248$. We find that 12\% of the final catalogue has unassigned redshifts. The final redshift distribution can be seen in the second panel of Fig.~\ref{fig:intrinsic_ell}.

To calculate the gravitational shear, $g$, from the galaxy ellipticity, $\epsilon$, we measure the shear susceptibility tensor, $G_1$ (where $g=\epsilon/G_1$). Measuring this on an individual galaxy is very noisy, so it is carried out over a population. $G_1$ is known to be a function of the galaxy signal-to-noise ratio (SNR) \citep{COSMOSintdisp}; however, here we find significant evidence that this is a function of both SNR and galaxy size in the UNCOVER data. By limiting the functional form to just SNR we bias the shear measurements. We thus bin all the observed shears as a function of the SNR and galaxy size and use a linear interpolator. This gives a much better model for the shear susceptibility of each individual galaxy. The top right panel of Fig.~\ref{fig:intrinsic_ell} shows the two-dimensional model for the shear susceptibility as a function of signal-to-noise and galaxy size. This gives us our final shear estimate.
 
 We next cut all galaxies that lie too close to the strong lensing regime as these shapes are not reliable. We adopt the strong lensing model from \citet{a2744_bergamini}, interpolating the convergence field on to each galaxy and removing all galaxies that have a convergence $\kappa>0.7$. We then optimise the catalogue for choices of magnitude cuts, size cuts and what \emph{mult} option to choose (where \emph{mult} is a {\tt pyRRG} scaling factor of the {\tt SExtractor} galaxy size: \citet{drizzlepars} found that this should be $2$ for HST). To make this choice we maximise the shear signal within 300\,kpc of the inner core. We try a variety of different optimisation schemes, such as best fitting a Navarro--Frenk--White (NFW; \citealt{NFW}) profile and total signal-to-noise, and in all cases the final result does not change. This method also reflects a conservative choice since a more centrally concentrated profile is more CDM-like. We find the best fitting values for f115w/f150w are \emph{mult}=2/2, size cut=2.75/2.75, SNR cut=4/0, upper magnitude cut=27.5/27.5. We reach a final galaxy density of 240 galaxies per square arc-minute.

\subsection{Catalogue validation}\label{sec:bmodes}

\begin{figure*}
\centering
\includegraphics[width=\textwidth]{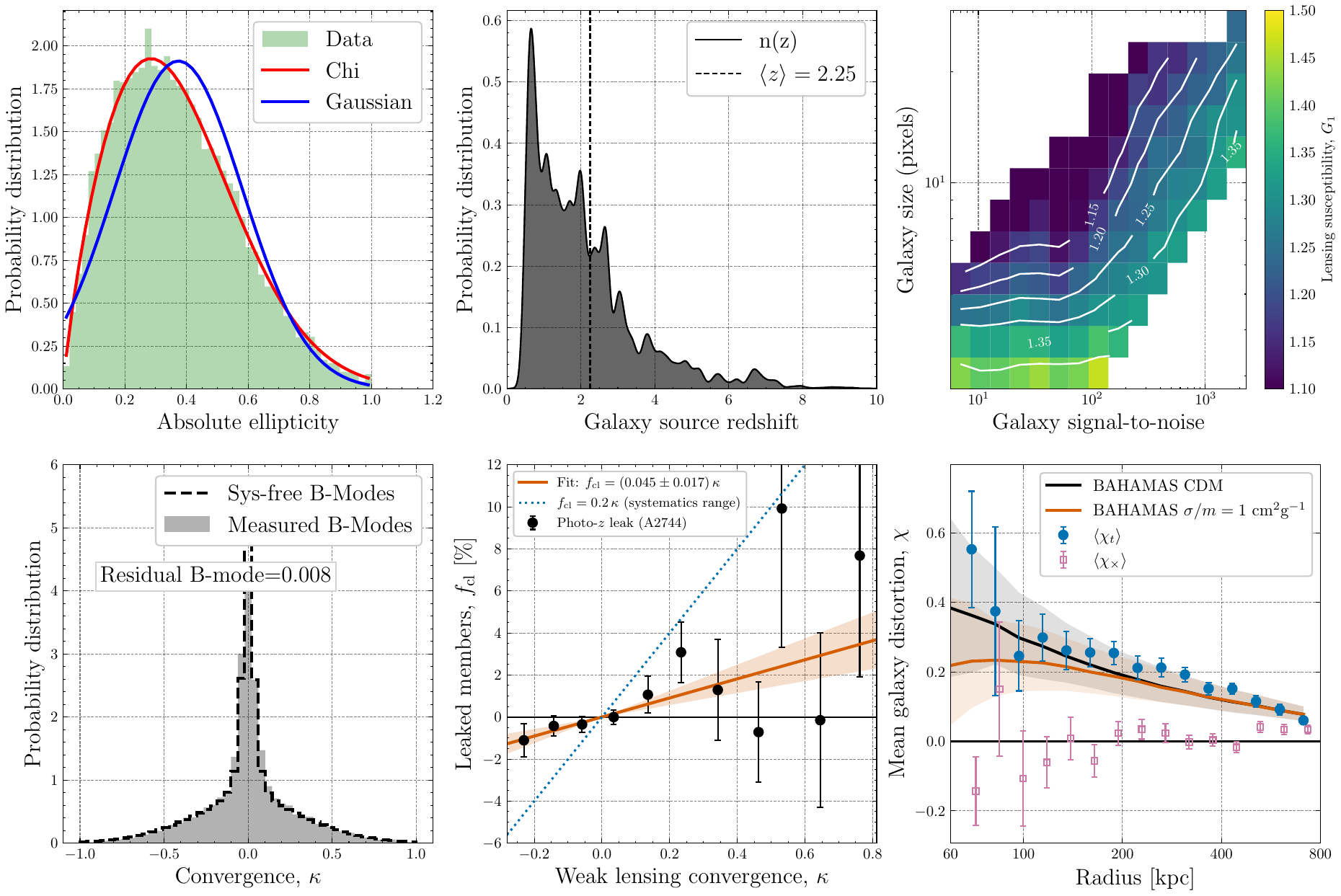}
\caption{ {\it Intrinsic ellipticities:} To forward model the data we measure the intrinsic ellipticity distribution from the data and fit a $\chi$ distribution (red) since the often assumed Gaussian (blue) is not a good fit to the data. {\it Photometric redshifts:} The second panel shows the redshift distribution from the UNCOVER data of our source sample \citep{uncovers_dr4}. The vertical dotted line shows the lensing-weighted mean redshift. {\it Shear susceptibility:} The third panel shows the average shear susceptibility tensor as a function of galaxy signal-to-noise ratio and galaxy size, with the fitted model shown as solid white lines. {\it B-mode test:} The bottom left panel shows the measured convergence B-mode signal in the data (grey histogram) and the systematic-free rotated B-mode signal (dashed histogram). We find that the catalogues have a residual B mode of $\kappa_B\sim0.008$, one and a half orders of magnitude below the E-mode signal.  {\it Cluster member leakage:} The bottom-middle panel shows the fraction of source galaxies in the redshift bin $0.45<z<0.6$ as a function of weak lensing convergence. The rise suggests that cluster members are leaking into the source distribution at about the $\sim2\%$ level.  {\it Main halo shear profile:} The final panel shows the weak lensing profile of the main halo in blue and the cross-shear in pink. The black and orange lines are the average shear profile of clusters that have been matched in mass and environment to A2744 from BAHAMAS-CDM and BAHAMAS $\sidm=1$\cpg, respectively.}
\label{fig:intrinsic_ell}
\end{figure*}

We test our catalogue for signatures of residual PSF and other astronomical effects that manifest themselves as divergence-free B modes (Eq.~\ref{eqn:emode}). To do this, we first create a suite of perfect `systematic-free' B-mode maps by randomly rotating the galaxies and inverting using the classic Kaiser--Squires method \citep{KS93} (see Eq.~\ref{eqn:emode}). We then flatten each map and compare the distribution of B-modes to the measured distribution. If there are no B-modes, these should be identical. The bottom-left panel of Fig.~\ref{fig:intrinsic_ell} shows the two distributions. We find that the residual B modes are $\kappa_B=0.008$, one and a half orders of magnitude lower than the signal, $\kappa_E\sim0.2$.

Next we test for cluster-member contamination as this represents a real systematic in our work. Although we already remove all galaxies with photometric redshift $z<0.45$ (three times the photometric redshift error above the cluster redshift), leakage can still occur. We therefore estimate the leakage: to do this we correlate the fraction of galaxies that lie in the redshift range $0.45<z<0.6$ with the weak lensing convergence. If there is no leakage, this should stay constant for all convergence bins; however, if there is leakage we will see an increase in denser regions. The bottom-middle panel of Fig.~\ref{fig:intrinsic_ell} shows the result. We find evidence for cluster member leakage at the 2\% level. We show later that this does not impact our results.

Finally, we test the main halo for systematics. We measure the shear and cross-shear profile, and also show the mean shear profile from the BAHAMAS CDM and SIDM $\sidm=1$\cpg\ for all halos within 0.2\,dex of the Jauzac mass \citep[][hereafter J15]{A2744_HFF} and shown in the bottom-right panel of Fig.~\ref{fig:intrinsic_ell}. We find that the shear profile of A2744 is consistent with CDM and SIDM, with a slight excess at 200--400\,kpc. We also find the cross-shear is consistent with zero.

To bin the catalogue into a form suitable for a convolutional neural network, we centre the cluster on the maximum Kaiser--Squires convergence pixel, and bin the shear into two-channel images of $100\times100$ pixels with a field of view of 2\,Mpc (a resolution of 20\,kpc). The first column of Fig.~\ref{fig:data} shows the first (top) and second (bottom) components of the binned shear, and the second column shows the corresponding convergence E-mode (top) and B-mode (bottom) maps (Eq.~\ref{eqn:kappa}).

\section{Simulations and forward modelling}\label{sec:sims}

\subsection{Simulation suites}\label{sec:sim_suites}

We train our machine-learning method on two suites of SIDM simulations. The first is BAHAMAS-SIDM \citep{RobertsonBAHAMAS}, a $400\,h^{-1}$\,Mpc cosmological box with a sub-grid model based on the OWLS project \citep{OWLS}, consisting of three SIDM models ($\sidm=0.1$, 0.3, and 1.0\cpg) and three versions of CDM with differing levels of black-hole feedback. BAHAMAS-SIDM consists the 300 most massive clusters, projected in three dimensions over four redshifts, totalling 3600 extracted galaxy clusters per dark matter model. The second is DARKSKIES \citep{darkskies}, a suite of 100 zoom-in hydrodynamical simulations consisting of four SIDM models ($\sidm=0.01$, 0.05, 0.1, and 0.2\cpg) and one CDM model.

To test the CDM predictions independently of the training data, we additionally use two CDM-only suites that originate from different groups, codes, validation procedures, and calibration schemes: 352 clusters from the TNG-Cluster simulations \citep{tngcluster,tng50}, and three simulations from the FLAMINGO project \citep{flamingo,flamingo_calibrate}, spanning the fiducial, weak-, and strong-feedback runs (fiducial, fgas$+2\sigma$, and fgas$-2\sigma$ models), resulting in 3000 clusters in total.

\subsection{Mock weak-lensing maps}\label{sec:mocks}

We extract projected mass maps from the BAHAMAS, DARKSKIES, TNG-Cluster, and FLAMINGO simulations. For BAHAMAS, we select the 300 most massive clusters in the cosmological volume from four snapshots ($z=0.000$, 0.125, 0.250, and 0.375). For each cluster we project the total mass density along all three axes, integrating along a depth of 10\,Mpc, resulting in a total of 3600 samples per model. For DARKSKIES, we use all 100 zoom-in volumes and project the full simulation box along the line of sight. Using the same four snapshots results in 1200 samples per model. For TNG-Cluster, we extract all 352 halos and again project the entire box, while for FLAMINGO we select the 1000 most massive halos. Each projected map is divided into $2\times2$\,Mpc postage stamps with a spatial resolution of 20\,kpc, producing surface mass density maps, $\Sigma$. We convert the projected mass maps into weak-lensing convergence via
\begin{equation}
    \kappa(\vec{\theta}) = \frac{\Sigma(\vec{\theta})}{\Sigma_\text{crit}},
    \label{eqn:kappa}
\end{equation}
where $\vec{\theta}$ is the position on the sky and
\begin{equation}
    \Sigma_\text{crit}(z_\text{l},z_{\text{s}}) = \frac{c^2}{4\pi G}\frac{D_\text{s}}{D_\text{l} D_\text{ls}},
    \label{eqn:critical_kappa}
\end{equation}
where $D_\text{s}$, $D_\text{l}$, and $D_\text{ls}$ are the angular diameter distances between the observer and the source, the observer and the lens ($z_\text{l}=0.305$), and the lens and the source, respectively. Here the source redshift is taken as the mean redshift of galaxies in a given pixel, meaning that the redshift varies across the field with a realistic distribution. From the convergence field we compute the gravitational shear in Fourier space,
\be
\tilde{\gamma}_1(\vec{\ell}) = \frac{\ell_1^2 - \ell_2^2}{\ell^2}\,\tilde{\kappa}(\vec{\ell}),~~~~
\tilde{\gamma}_2(\vec{\ell}) = \frac{2\ell_1\ell_2}{\ell^2}\,\tilde{\kappa}(\vec{\ell}),
\label{eqn:emode}
\ee
where the tilde denotes the Fourier transform, $\vec{\ell}$ is the two-dimensional wave vector, and $\kappa=\kappa_E+{\rm i}\kappa_B$, where $\kappa_E$ is the curl-free E-mode signal and $\kappa_B$ is the divergence-free B mode, which is zero in the absence of systematics. We use the {\tt lenspack}\footnote{\url{https://github.com/CosmoStat/lenspack}} package to perform the Fourier transform and invert the convergence maps. Since observations measure the reduced shear rather than the shear itself, we compute
\be
g = \frac{\gamma}{1-\kappa}.
\ee
This procedure creates two-dimensional, noise-free maps. We then forward-model these maps to mimic the observational characteristics of the UNCOVER dataset. The two dominant sources of noise are the observational tiling and sparse sampling of background galaxies, which produce an irregular shear field, and the intrinsic shapes of galaxies.

\begin{figure*}
\centering
\includegraphics[width=\textwidth]{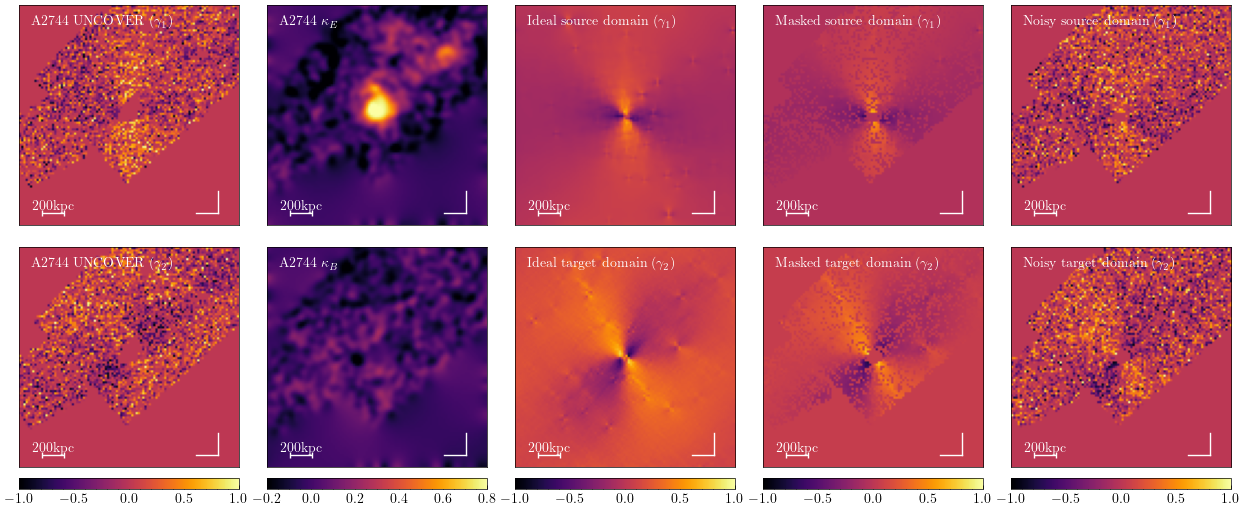}
\caption{Observed data and the forward-modelling process. The first column shows the measurement of $\gamma_1$ ($\gamma_2$) from A2744 in the top (bottom) row, and the second column the convergence E-mode (B-mode) map in the top (bottom) row. The third column shows the idealised $\gamma_1$ ($\gamma_2$) from an example simulated cluster in the top (bottom) row. The fourth column shows the same data but now sampled at the positions of the galaxies in the concatenated true shear catalogue. The final column shows the data when a realistic intrinsic galaxy ellipticity distribution is added. This should mimic the data seen in the first column. In each case the colour bar at the bottom of each column corresponds to the range for both panels in the same column.}
\label{fig:data}
\end{figure*}

To reproduce the observational mask we take the true positions of galaxies in the UNCOVER dataset and interpolate the simulated shear field to those locations. We remove all galaxies with $\kappa>0.7$, since the weak-lensing approximation is no longer valid in this regime \citep{weakLensingInStrongRegion}. We train directly on the two-dimensionally binned gravitational shear (and not projected mass as in H24). Fig.~\ref{fig:data} illustrates the forward-modelling process: the third column shows the idealised shear of an example cluster, the fourth column shows the same cluster sampled at the positions of the galaxies in the UNCOVER catalogue, illustrating the natural tiling pattern of A2744 and the gaps where no source galaxies are present, and the fifth column shows the result once intrinsic shape noise is added.

\subsection{Shape noise}\label{sec:shape_noise}

We then add intrinsic shape noise to each galaxy. Following \citet{gravitational_lensing}, and defining the ellipticity as $\chi=(a^2-b^2)/(a^2+b^2)$, where $a$ and $b$ are the semi-major and semi-minor axes, respectively, the observed ellipticity of the $i$th galaxy (expressed as a complex number, $\chi=\chi_1+{\rm i}\chi_2$) is
\be
\chi_{\rm O} = \frac{\chi_{\rm I} + 2g + g^2\chi^*_{\rm I} }{ 1 + |g|^2 + 2\,\mathrm{Re}(g\chi_{\rm I}^*) },
\ee
where $\chi_{\rm I}$ is the intrinsic galaxy ellipticity and the asterisk denotes the complex conjugate.

To characterise the intrinsic ellipticity distribution, we measure the ellipticities of galaxies directly in the UNCOVER field (green histogram in the top-left panel of Fig.~\ref{fig:intrinsic_ell}). Modelling each ellipticity component as Gaussian provides a poor fit. Instead, we model the distribution of ellipticity magnitudes using a Chi distribution,
\be
\chi_{\rm I}(x;k)=\frac{x^{k-1}e^{-x^2/2}}{2^{k/2-1}\Gamma\left(\frac{k}{2}\right)},\label{eqn:chi_intrinsic}
\ee
where $x=|\chi|/\sigma_\chi$ is the magnitude of the ellipticity scaled to the width of the distribution, and $k$ is the degrees of freedom. This choice is motivated by the fact that the measured image moments are Gaussian distributed, and taking a ratio of Gaussian distributed variables follows a Chi distribution. Allowing $k$ to vary provides a more flexible empirical model for the intrinsic ellipticity distribution. As shown by the red curve in the top-left panel of Fig.~\ref{fig:intrinsic_ell}, this model reproduces the observed distribution significantly better than the Gaussian approximation. Here we find $k=1.81$ and $\sigma_\chi=0.277$, consistent with what is found in COSMOS \citep{cosmosshear}.


For each galaxy we randomly draw intrinsic ellipticities from the fitted Chi distribution to generate mock shear maps, an example of which is shown in the final column of Fig.~\ref{fig:data}. Compared with the A2744 data in the first column, which use the same colour scale, the simulated maps reproduce both the amplitude and the signal-to-noise ratio of the observed data.

\section{Method}\label{sec:method}

\subsection{Overview}\label{sec:overview}

Our goal is to learn a mapping between weak-lensing maps and the dark matter self-interaction cross-section while ensuring that the learned signal is robust to differences between simulation suites and to observational noise. The main challenge is that cosmological simulations are not identical: DARKSKIES and BAHAMAS are generated with different numerical methods, sub-grid physics, and resolution, which introduce simulation-specific features that are unrelated to the underlying dark matter physics. A model trained naively on a single simulation may therefore learn to exploit these artefacts rather than the physical signal of interest, limiting its ability to generalise. To mitigate this problem, our methodology combines domain adaptation, controlled noise injection, and ensemble modelling to ensure that the learned representation captures features that generalise across simulations and remain robust under realistic observational conditions.

In practice, we first train a base model on noise-free simulations so that the network learns the underlying physical signal before being exposed to observational noise. Domain adaptation is applied during this stage to align the latent representations of the two simulation suites and suppress simulation-specific features. We then progressively introduce observational noise through forward-modelled data, allowing the model to adapt to realistic weak-lensing conditions while retaining the learned signal. The overall procedure is as follows:
\begin{enumerate}
    \item Randomly split the two simulation suites into training (80\%) and test (20\%) sets.
    \item Train a base model for 100 epochs on noise-free images while aligning the learned features across simulation suites using domain adaptation.
    \item Continue training while progressively increasing the noise level every 10 epochs.
    \item Analyse the model output only for clusters that are environmentally matched to A2744.
    \item Repeat the entire procedure 30 times using different train--test splits and weight initialisations.
\end{enumerate}

\subsection{Network architecture}\label{sec:architecture}

Selecting an appropriate backbone architecture in deep learning is often an empirical process. We evaluated several architectures, including Inception \citep[as used in H24;][]{inception}. However, we found that the pre-trained SqueezeNet version 1.1 \citep{SqueezeNet} returned the highest accuracy when classifying dark matter models, while also having the advantage of being computationally efficient. The SqueezeNet backbone is preceded by a dynamic pooling layer that adaptively smooths the input data using different kernels, analogous to applying different smoothing scales to mass maps. The network is followed by a classification module that applies a soft-max layer and selects the index of the largest output.

\subsection{Domain adaptation}\label{sec:da}

To ensure that the learned features generalise across simulations, we incorporate domain adaptation (DA). DA mitigates the distribution shift between a labelled source domain (BAHAMAS) and an unlabelled target domain (DARKSKIES), with the aim of improving target-domain performance while retaining strong performance on the source domain. This step is particularly important because astrophysical observations are inherently uncertain and the availability of simulations is limited, making the problem fundamentally data-constrained.

We evaluate two DA strategies, namely maximum mean discrepancy \citep[MMD;][]{MMD_deeplearning} and the conditional domain adversarial network \citep[CDAN;][]{CDAN}. These methods were selected because they represent two widely used and complementary approaches to domain alignment. MMD performs distribution matching by explicitly minimising the discrepancy between the source and target feature distributions, providing a simple and stable mechanism for feature alignment. In contrast, CDAN is an adversarial DA method in which a domain discriminator is trained to distinguish source from target features while the feature extractor is trained adversarially to produce domain-invariant representations. By conditioning the discriminator on the classifier predictions, CDAN can capture more complex, class-dependent discrepancies between domains. In practice, we find that introducing MMD significantly degrades the performance in the source domain while providing only marginal improvements in the target domain. CDAN, however, preserves the performance in the source domain while improving results in the target domain.

To further quantify the degree of alignment between the source and target domains, we compute the $\mathcal{A}$-distance, a commonly used measure of domain discrepancy. The $\mathcal{A}$-distance is derived from the error of a classifier trained to distinguish between samples from the two domains and measures how easily the domains can be separated in the learned feature space. Larger values indicate that the domains are more distinguishable, while smaller values indicate better alignment between the feature distributions. We find that the $\mathcal{A}$-distance decreases from 0.26 without DA to $0.16\pm0.13$ when applying CDAN, indicating that the learned representations of the two simulated domains become 30\% less distinguishable while preserving predictive performance in the source domain. Based on these tests, we adopt CDAN as the DA method for the remainder of this work.

\subsection{Training}\label{sec:training}

We formulate the training process as an ensemble of binary classification tasks: for each sample, the model is asked to classify it as either CDM or SIDM, irrespective of the cross-section. To improve generalisability, labels are used only from the BAHAMAS simulations, while the CDAN adaptation loss accounts for the alignment between the DARKSKIES and BAHAMAS feature distributions; DARKSKIES is therefore treated as an unlabelled domain. We adopt a binary formulation because the SIDM cross-section spans several orders of magnitude, while CDM corresponds to the limiting case of zero cross-section and is therefore not naturally embedded within a continuous parametrisation. Treating the problem as binary classification avoids the ambiguities that arise when modelling the cross-section directly in linear or logarithmic space and provides a more stable training objective. In this formulation, classification becomes easier for larger SIDM cross-sections and more difficult for smaller ones, naturally reflecting the decreasing physical differences between the SIDM and CDM regimes. As a result, the network is free to organise its internal representation according to the distinguishability of the models. The model output prior to the final classification head therefore becomes ordered in cross-section and can be used as a continuous observable. We exclude the BAHAMAS $\sidm=1.0$\cpg\ simulations during training, as this large cross-section dominates the loss function; however, these simulations are included in all evaluation tests.

After training the base models, we fine-tune on the forward-modelled data. Applying our model directly to fully noisy data produced inconsistent predictions across the two simulation domains. To mitigate this, we gradually increase the noise level during training by progressively increasing the Chi width parameter, $\sigma_\chi$, from zero to its fitted value in steps of 20\%. 

To improve the accuracy of our estimates and to derive uncertainties, we repeat this procedure 30 times with a random 80/20 train--test split and randomly initialised weights, creating an ensemble of 30 trained models (beyond 30 models we see only incremental improvements in the ensemble accuracy). For each model we remove the final classifier, replace it with a soft-max, and compute the mean output for each set of simulated self-interaction cross-sections. We refer to this as the probability of SIDM, $p({\rm SIDM})$, which we compare to the corresponding output for the observed data.

\subsection{Inference}\label{sec:inference}

Comparing simulations directly with observations, via a learned summary statistic, $t$, has become commonplace in cosmology, with a robust framework based on Bayesian statistics \citep{DELFI}. This framework takes a (regularly spaced) grid of simulated parameters, $\theta$, and finds the conditional density of the summary statistic, given those parameters, $p(t|\theta)$, or the parameter given the data, $p(\theta|t)$. However, these require that simulations are sampled continuously through the parameter space, and observations with a describable selection function. Here (and in most samples of galaxy cluster observations), we have neither. Thus, in order to compare our simulations to observations we must treat the simulation-based inference (SBI) framework slightly differently. We first identify the summary statistic, $t$, which is the probability that the sample is from an SIDM cosmology, $p({\rm SIDM})$. We then match clusters to the environment of A2744. To do this we take the total mass inside 750\,kpc from J15, finding $\log(M/M_\odot) = 14.735^{+0.10}_{-0.13}$. We then weight the output of each cluster based on the distance from this measurement, normalised to the density of simulated clusters at that mass, such that we do not overweight clusters of a given mass, i.e.
\begin{equation}
\bar{p}_m({\rm SIDM}) = \frac{\sum_{i=1}^{N} w_i\,\frac{1}{K}\sum_{k=1}^{K} p_{m,i,k}}{\sum_{i=1}^{N} w_i},
\end{equation}
where
\begin{equation}
w_i = \frac{\mathcal{N}\!\left(\log M_i;\,\log M_{\rm A2744},\,\sigma_{\log M}\right)}{n(\log M_i)},
\label{eqn:mass_weighting}
\end{equation}
where $p_{m,i,k}$ is the $p({\rm SIDM})$ returned by model $m$ for the $k$th of $K=5$ shape-noise realisations of cluster $i$, $M_i$ is its projected mass within 750\,kpc, and $n(\log M)$ is a Gaussian kernel density estimate of the masses of the $N$ clusters being averaged (one simulation and cross-section), so that densely sampled masses are not over-weighted. The sum runs over all merging clusters, which we define as clusters with at least two components of mass ratio greater than 1/10 in the field. We take $\log(M_{\rm A2744}/M_\odot)=14.735$ (J15) and $\sigma_{\log M}=0.116$, the mean of its asymmetric $1\sigma$ errors ($+0.10$, $-0.13$). The model output for each cross-section is then the mean of $\bar{p}_m({\rm SIDM})$ over the 30 models.

\begin{figure}
\centering
\includegraphics[width=\columnwidth]{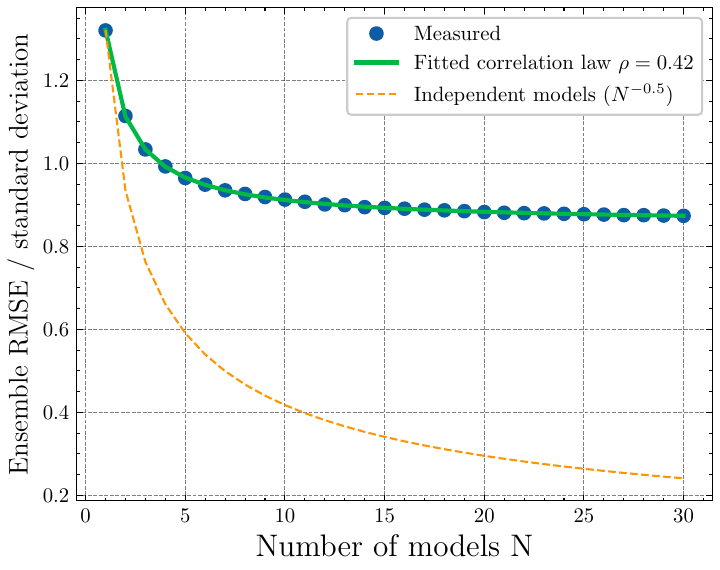}
\caption{Root mean square error (RMSE) of the ensemble as a function of the number of models, $N$. Since the models in our ensemble have been trained with overlapping training sets, their outputs are correlated, so the RMSE does not decrease as $N^{-0.5}$. We empirically calculate the correlation coefficient of the models in our ensemble and estimate the expected improvement by fitting Eq.~(\ref{eqn:corrmean}), finding a correlation coefficient of $\rho=0.42\pm0.01$. The improvement is marginal beyond 30 models.}
\label{fig:correlated_models}
\end{figure}

To estimate the uncertainty in the means we consider three main sources of statistical uncertainty: shape noise (the random distribution of source ellipticities), cluster-to-cluster (intra-simulation) variation due to differences in the physical environment, and simulation-to-simulation (inter-simulation) variation arising from calibration and fine-tuning. To capture the first two sources and estimate the uncertainty in the output for a given galaxy cluster, whether simulated or observed, we `bag' or `bootstrap' the training data by repeatedly drawing 80\% of the total available simulated data into sub-datasets and retraining the model. This is a classic method that produces an ensemble of models from which we can derive a distribution of outputs for an individual cluster \citep{bagging_predictors}. Since each sub-dataset contains an independently drawn distribution of intrinsic ellipticities at each training epoch, the resulting ensemble should capture the uncertainty due to shape noise. However, this approach does not fully capture cluster-to-cluster variations, because the sub-datasets contain partially overlapping samples, resulting in correlated models. The root mean square error (RMSE) of an ensemble of correlated models is expected to decrease as \citep{correlated_ensemble}
\be
\sigma_{\rm corr} = \sigma\sqrt{\frac{1-\rho}{N} + \rho},
\label{eqn:corrmean}
\ee
where $N$ is the number of models, $\sigma$ is the standard deviation, and $\rho$ is the correlation between models. In the case where there is no correlation ($\rho=0$), we recover the classic $1/\sqrt{N}$ scaling of independent estimators. In the case of fully correlated models ($\rho=1$), additional models do not improve the error. To determine $\rho$ we measure the uncertainty in the mean model output for galaxy clusters in the BAHAMAS simulations as a function of increasing ensemble size. We find a correlation coefficient of $\rho=0.42\pm0.01$, meaning that the RMSE decreases significantly more slowly than expected for independent estimators. Fig.~\ref{fig:correlated_models} shows the RMSE as a function of ensemble size, together with the fit of Eq.~(\ref{eqn:corrmean}), and the expected scaling of independent estimators.

\section{Results}\label{sec:results}

\begin{figure*}
\centering
\includegraphics[width=\textwidth]{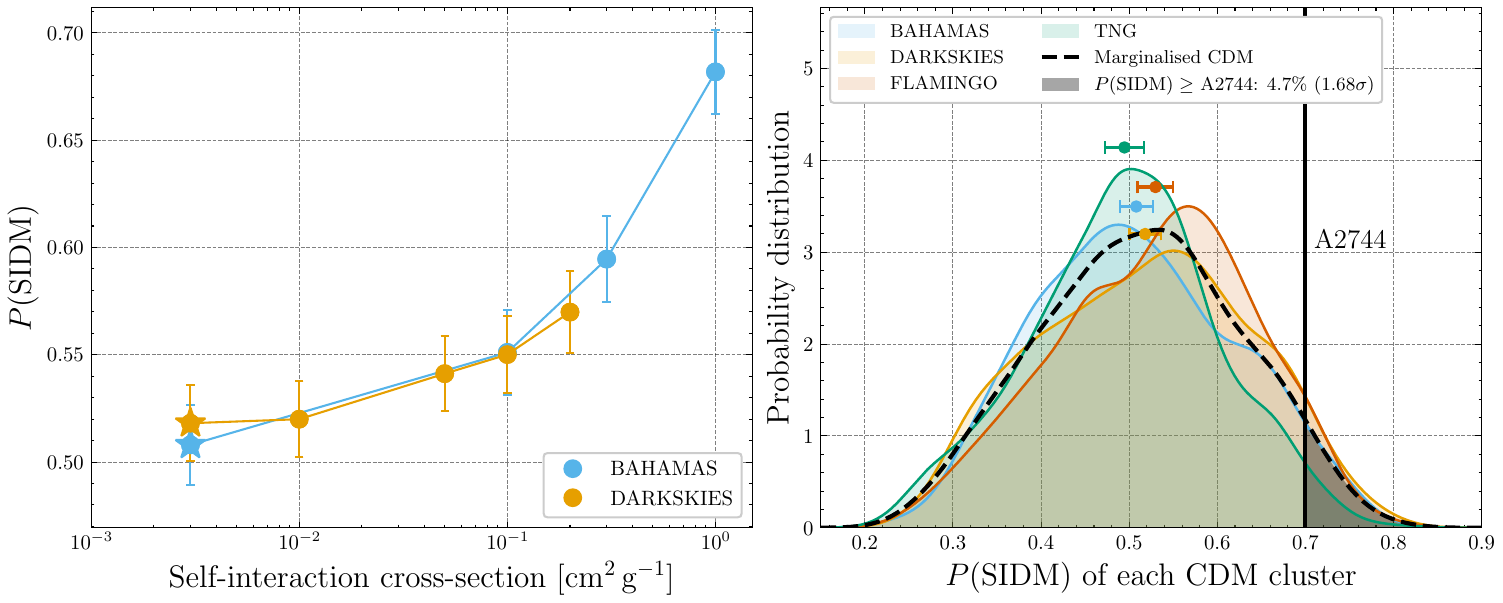}
\caption{\textit{Left:} Mean output of the 30 trained machine-learning models as a function of cross-section for BAHAMAS (blue) and DARKSKIES (orange). The stars denote CDM, including TNG-Cluster (green) and FLAMINGO (red), placed for the purposes of the figure at an arbitrary CDM$_{\rm eff}=3\times10^{-3}$\cpg. \textit{Right:} Comparison of the distribution of machine-learning outputs between the different CDM simulations, including all three CDM versions of BAHAMAS (blue), DARKSKIES (orange), TNG-Cluster (green), and all three versions of FLAMINGO (red). We show the final marginalised distribution as a dashed black line. The vertical black line shows the mean $p({\rm SIDM})$ value from A2744. We find that this is discrepant from the simulations at \discrep ($\nsigma\sigma$) confidence.}
\label{fig:final_model_weighting_with_data}
\end{figure*}

The left-hand panel of Fig.~\ref{fig:final_model_weighting_with_data} shows the mean model output for BAHAMAS (blue) and DARKSKIES (orange) as a function of cross-section. We find that the $p({\rm SIDM})$ for the two domains agrees extremely well at all cross-sections. This is a remarkable result given the different codes, resolutions and baryonic hyper-parameter tuning.
From this we first aim to test whether A2744 is consistent with CDM features. To do this we blindly apply the trained models to the two fully independent CDM-only suites: TNG-Cluster and FLAMINGO (Sect.~\ref{sec:sim_suites}). We process these datasets in the same way and show the resulting probability distributions, together with the CDM runs from BAHAMAS and DARKSKIES, in the right-hand panel of Fig.~\ref{fig:final_model_weighting_with_data}, with their mean and error in the mean in the horizontal error bars. We find that all CDM simulations are mutually consistent, with an inter-simulation scatter of $\sigma_{\rm CDM}=0.013$, less than the mean intra-simulation scatter of $\langle\sigma_{\rm CDM,i}\rangle=0.020$. This shows that the major source of uncertainty is cluster-to-cluster variation and shape noise, and not differences between simulations. We marginalise over the CDM simulations (dashed line) and measure the $p({\rm SIDM})$ from A2744. We find the mean value of $p(A2744)=0.700\pm0.061$, and determine that the marginalised CDM distribution is inconsistent with the observations at a one-tailed confidence of \discrep ($\nsigma\sigma$).


\begin{figure}
\centering
\includegraphics[width=\columnwidth]{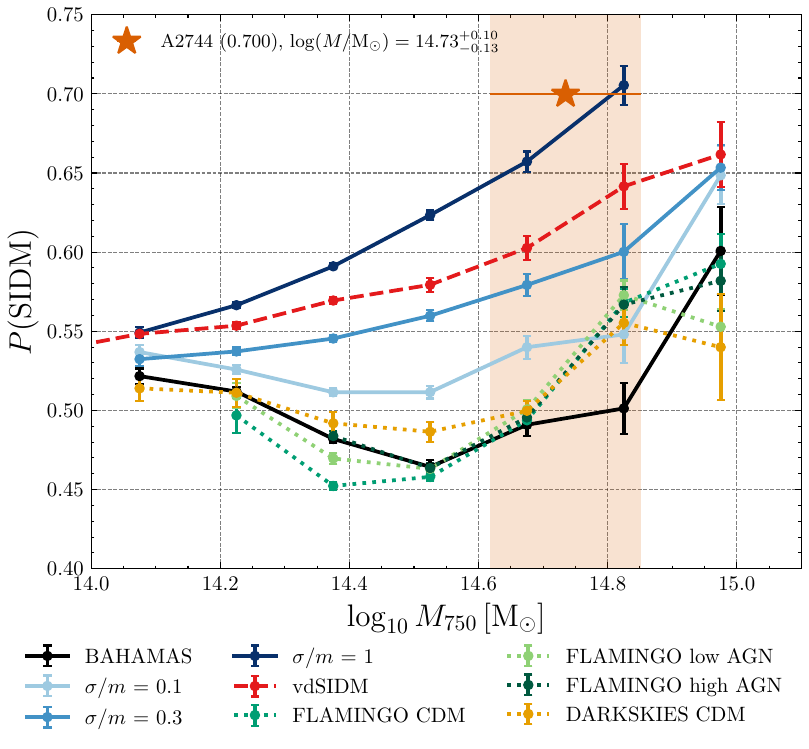}
\caption{The dependence of $p({\rm SIDM})$ as a function of mass within 750kpc and simulations. We show the BAHAMAS suite including both CDM and SIDM, the velocity dependent cross-section, and the different FLAMINGO and DARKSKIES CDM simulations.}
\label{fig:p_vs_mass}
\end{figure}

We now separate the halos in terms of their mass inside 750\,kpc. We show the results in Fig.~\ref{fig:p_vs_mass} where we show for different simulations, CDM and SIDM the dependence of $p({\rm SIDM})$ as a function of mass plus the measurement from this work. We find that CDM has a completely different dependence on mass to SIDM. We see that in all CDM cases the value drops initially and then rises, whereas SIDM does not exhibit this drop. We see that increasing the mass brings the value of A2744 into alignment with the mean of the highest BAHAMAS cross-section.

\subsection{Sensitivity maps}\label{sec:sensitivity}

\begin{figure*}
\centering
\includegraphics[width=\textwidth]{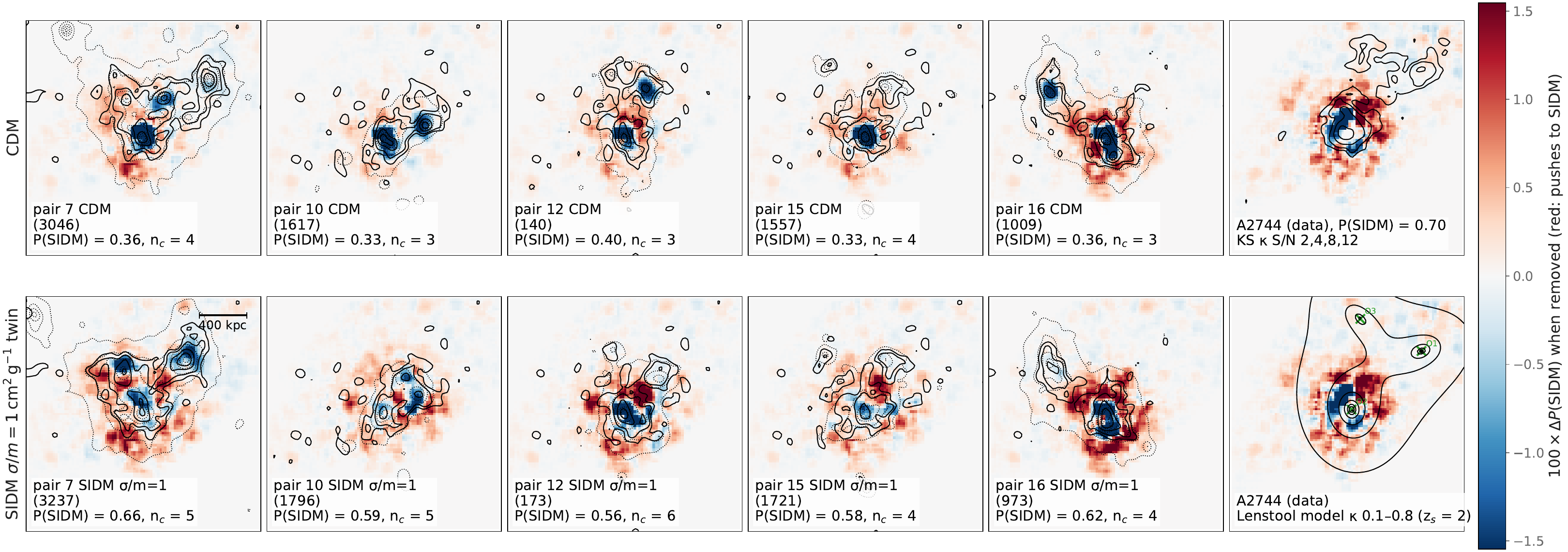}
\caption{Sensitivity maps showing which regions of a galaxy cluster the machine-learning model is most sensitive to when distinguishing dark matter self-interactions, obtained by systematically masking $4\times4$ blocks of pixels in the data and recomputing the mean model output. The first five panels show analogue galaxy clusters for two different dark matter models (top CDM and the twin SIDM, $\sidm=1$\cpg), and the final column shows the observation of the A2744 field. We show regions that prefer SIDM in red and regions that prefer CDM in blue. We also show the forward modelled SNR weak-lensing maps in thick black lines in increasing SNR of 2,4,8, and 12, and the dotted contours are convergence starting at $\kappa=0.1$ and increments of $\delta\kappa=0.1$. For A2744 we show the same sensitivity maps, the top panel shows the same weak-lensing SNR map (from Kaiser--Squires) and the bottom shows the best-fitting model from {\tt Lenstool}.}
\label{fig:sensitivity_map}
\end{figure*}

If we are to trust our detection, we must gain physical insight into where the machine-learning model extracts its signal. We construct a sensitivity map by iteratively masking blocks of $4\times4$ pixels in the data (with a stride of 1, such that consecutive blocks overlap) and recomputing the mean model output. If masking a given block leads to a large change in the average model output, the pixels in the block are inferred to carry greater weight in the final inference. We first carry this out on five analogous clusters found in the BAHAMAS CDM and $\sidm=1.0$\cpg\ simulations. To do this, we identify all merging clusters with an enclosed mass within 0.15\,dex of A2744. We show the analogues in the first five columns of Fig.~\ref{fig:sensitivity_map}, where red pixels correspond to regions that prefer a higher cross-section and blue regions that prefer CDM. We also overlay the forward-modelled weak-lensing signal-to-noise maps, $\kappa/\sigma_{\kappa_B}$, and true convergence in dotted contours beginning at $\kappa=0.1$ with 0.1 increments. In the final column we show the sensitivity map of A2744. The top row shows the SNR map from the Kaiser--Squires inversion, the bottom shows the best-fitting model returned by {\tt Lenstool}. We find in all cases that the cores of the halos are sensitive to CDM and the outer regions, in between halos, are sensitive to SIDM. This suggests that the model is sensitive to particles being stripped from the core, either through a merger or through natural scattering (such that an excess is seen even in the relaxed case). Importantly we see the same pattern in A2744, implying that it is finding the same physical property. We see that the strongest SIDM signal is coming from the bridge between the halos. Moreover, the cores of the NW and W halos exhibit no CDM properties, in contrast to the CDM analogue in the previous column, whose NE merging component shows a clear CDM preference that its SIDM twin lacks. 

\begin{figure}
\centering
\includegraphics[width=\columnwidth]{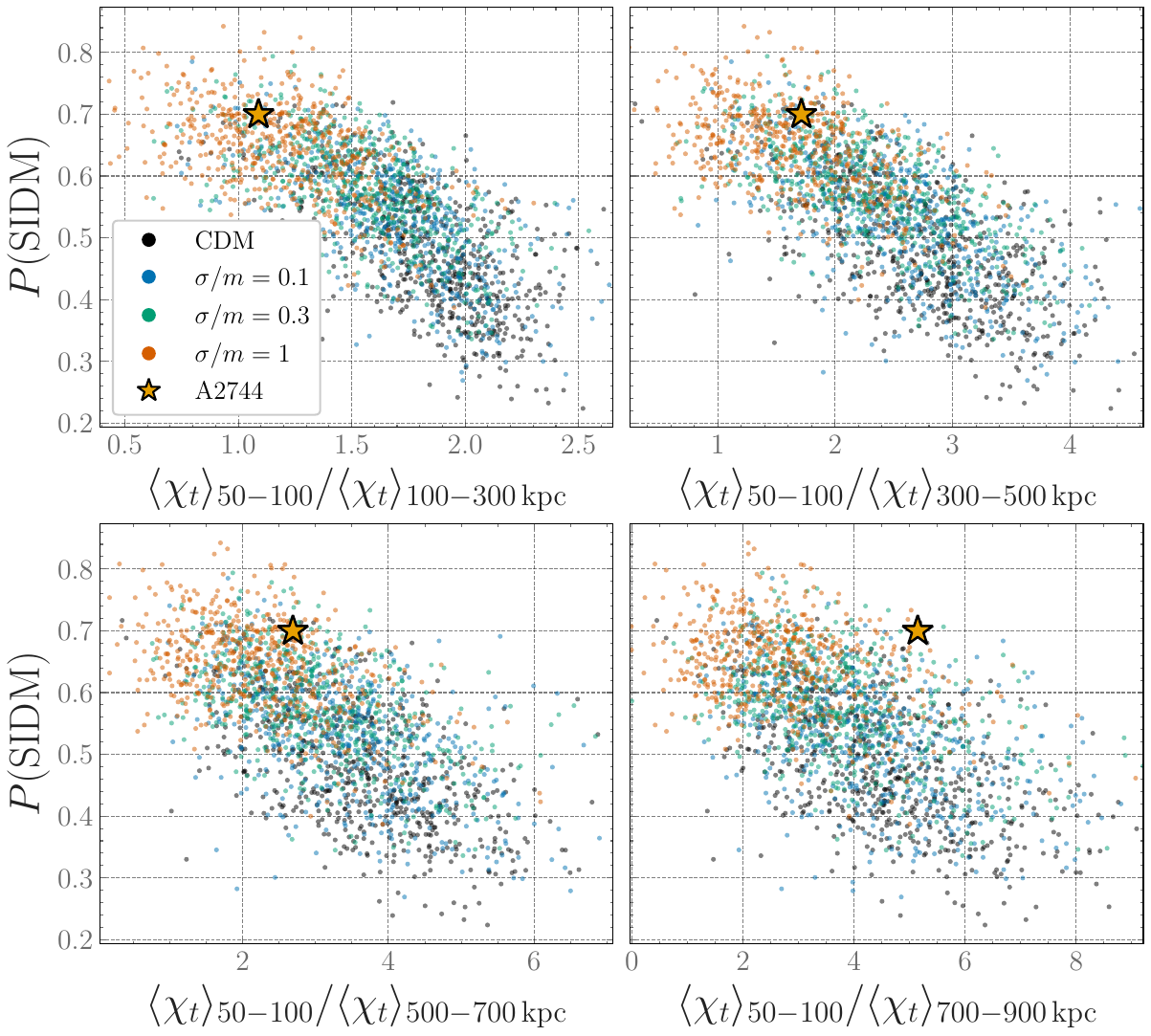}
\caption{Correlated $p({\rm SIDM})$ with the ratio of shears between the inner 50--100\,kpc shell and different annuli. Each sample represents a cluster from a different simulation. The star shows the value of A2744. We find the mean correlation between them is $-0.68$ and that in most cases A2744 is consistent with other clusters at the same ratio, except the outer annuli, where it has an elevated $p({\rm SIDM})$ for its ratio, suggesting that additional information is used other than just the profile to disentangle SIDM and CDM.}
\label{fig:shear_ratio}
\end{figure}

These sensitivity maps clearly show that the ML model is finding a relationship between the core of the halo and the outer regions. We therefore show in Fig.~\ref{fig:shear_ratio} the ratio of the mean shear between 50--100kpc of the main halo and different radial annuli correlated against $p({\rm SIDM})$. We find a strong correlation between the two, with a mean Spearman rank correlation of $-0.68$. We also show the A2744 value as a star. We see that in the inner annuli the $p({\rm SIDM})$ assigned to A2744 is typical for a cluster with that ratio; however, at outer annuli, A2744 has a higher $p({\rm SIDM})$ compared to other clusters of the same ratio, meaning that the ML model finds additional information at these radii not accounted for by purely this ratio. Most likely this is some asymmetry in the ratio as we see in the sensitivity maps.


The sensitivity analysis also highlights two key advantages of combining weak lensing with machine learning. First, strong lensing would not be sensitive to these regions, as they lie far from the locations of multiple images. Second, classical Bayesian approaches would struggle to model these complex regions and would therefore be less sensitive to such effects. These limitations likely explain why evidence for self-interactions in A2744 has not been identified previously.

\subsection{The self-interaction cross-section}\label{sec:cross_section}

We combine the results from the DARKSKIES and BAHAMAS simulations to obtain a final marginalised mean estimate of the model output as a function of cross-section. How we interpolate between these points to infer a cross-section is somewhat arbitrary; we therefore aim to do so in as model-independent a way as possible. We fit a Gaussian process\footnote{\url{https://scikit-learn.org/stable/modules/generated/sklearn.gaussian_process.GaussianProcessRegressor.html}} to the data. To enforce a monotonic value for the cross-section given the model output, we choose a Mat\'ern kernel with a length scale of 0.3 and $\nu=1.5$, plus a white-noise kernel with a noise level of $10^{-3}$ and a constant kernel with a value of 1.0. We also tested a cubic spline, an exponential functional fit to the learned scalar, and a random-forest regressor trained directly on the latent space, and find that the choice of inference model has little impact on the final estimate. We then invert the Gaussian process to obtain the posterior distribution of $\sidm$ given the observed model output.

\begin{figure*}
\centering
\includegraphics[width=\textwidth]{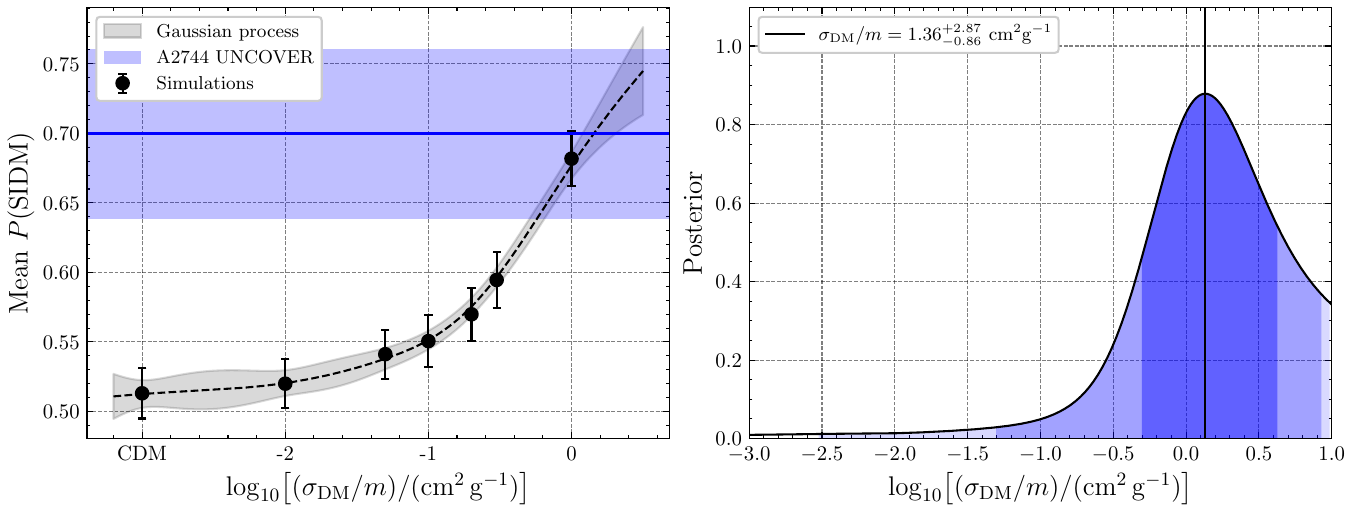}
\caption{Final inference of the cross-section. \textit{Left:} Final marginalised estimate of the mean model output as a function of cross-section (black points), and the Gaussian process (dotted line) fitted to interpolate between cross-sections. We show the observed distribution of model outputs as the blue histogram. We then invert this Gaussian process to derive a cross-section. \textit{Right:} Final posterior distribution as predicted by the Gaussian process. We show the maximum-likelihood value with the vertical line and the corresponding cross-section in the legend. The shaded regions show the integrated probability corresponding to the $1\sigma$, $2\sigma$, and $3\sigma$ confidence regions around the maximum-likelihood value.}
\label{fig:final_inf}
\end{figure*}

We now estimate the dark matter self-interaction cross-section directly from the A2744 UNCOVER data using the procedure described in Sect.~\ref{sec:inference}. The left-hand panel of Fig.~\ref{fig:final_inf} shows the marginalised model output as a function of cross-section, the Gaussian-process fit and its uncertainty, and the distribution of model outputs for the observation. The right-hand panel shows the resulting posterior distribution for $\sidm$. We obtain a cross-section of \sidmvalue.

\begin{figure*}
\centering
\includegraphics[width=\textwidth]{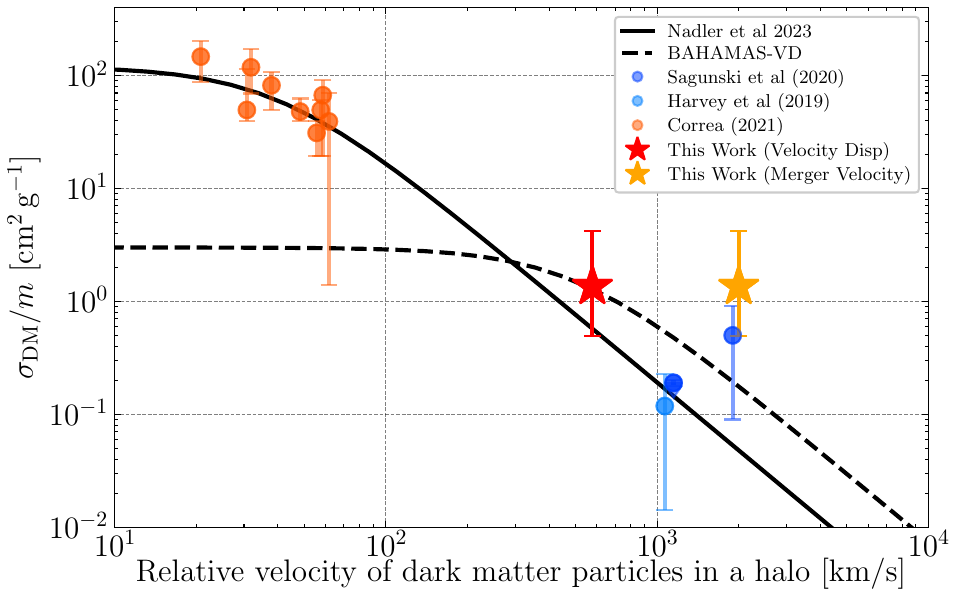}
\caption{Our measurement in the context of other constraints. If the self-interaction is velocity-dependent, then knowledge of the relative velocity of dark matter particles is required. This could either be the velocity dispersion of particles in the halo or the velocity of the merging components of A2744. We show the constraint under these two assumptions in red and yellow, respectively. We use the velocity dispersions from \citet{a2744_bergamini} to estimate the relative velocity of dark matter particles in the halo and the merger velocity from \citet{Mahler_A2744}. For comparison we show selected constraints from the literature, including estimates from dwarf galaxies \citep{Correa2021} and from groups and clusters of galaxies \citep{SIDM_BAHAMAS,Sagunski}, the solution proposed by \citet{nadler2023}, and the velocity-dependent, anisotropic model from \citet{RobertsonBAHAMAS}.}
\label{fig:particle_physics}
\end{figure*}

To estimate the characteristic relative velocity of collisions in A2744, we can either take the velocity dispersion of dark matter particles in the halo or the collision velocity of the halos. For the former, we adopt measurements from \citet{a2744_bergamini}, who report velocity dispersions for the two cluster halos of $\sigma_1=522.1^{+32.1}_{-32.2}$\,km\,s$^{-1}$ and $\sigma_2=633.9^{+21.1}_{-22.3}$\,km\,s$^{-1}$, and for the latter we take measurements from \citet{Mahler_A2744}, who report a collision velocity of $\sim2000$\,km\,s$^{-1}$. We present our measurement in Fig.~\ref{fig:particle_physics} alongside several representative constraints from the literature. We also show the velocity-dependent SIDM model proposed by \citet{nadler2023} (blue line), corresponding to parameters $\sigma_0=120$\cpg\ and $w=40$\,km\,s$^{-1}$, and the BAHAMAS velocity-dependent cross-section, which has $\sigma_0=2.0$\cpg\ and $w=560$\,km\,s$^{-1}$.

\section{Sensitivity to systematic errors}\label{sec:sys}

The measured weak gravitational lensing signal depends on many factors that may not exist in the simulations, potentially leading to a biased inference. We therefore carry out an exhaustive study of possible systematics to assess their impact on our final inference. We first examine how cuts in the observed galaxy catalogue and the choice of map resolution affect our inference (Sect.~\ref{sec:galaxy_selection} and Fig.~\ref{fig:galaxy_selection}). We then explicitly explore biases such as shape measurement and cluster-member contamination, injecting them into our simulations to test their impact on the final inference (Sect.~\ref{sec:systematics} and Fig.~\ref{fig:summarised_sys}).

\subsection{Data sensitivity}\label{sec:galaxy_selection}

\subsubsection{Magnitude and size cuts}
\begin{figure*}
\centering
\includegraphics[width=\textwidth]{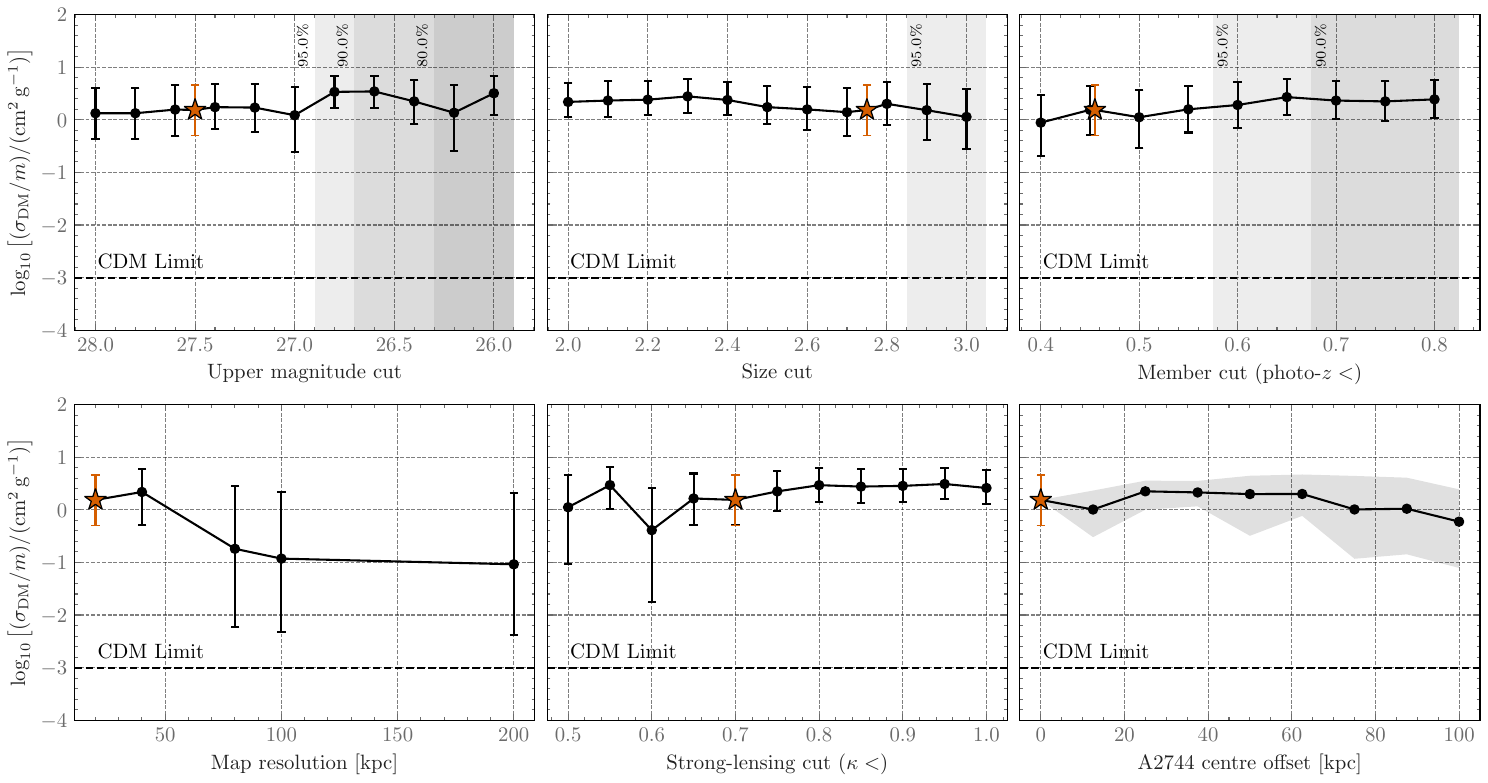}
\caption{Impact of the data selection on the inferred cross-section. \textit{Top row:} the faint (upper) magnitude cut, the size cut and the photometric-redshift cut that removes cluster members, each rebuilt from the raw catalogues. The shaded regions mark where fewer than 95, 90 and 80\% of the fiducial galaxies are kept. \textit{Bottom row:} the resolution of the weak-lensing map, the convergence above which galaxies are removed in the strong-lensing regime, and the offset of the map centre from the fiducial centre of A2744 (the mean over eight directions, with the range shaded). The star marks the fiducial setting and the dashed line the CDM limit ($\sidm=10^{-3}$\cpg). The estimated cross-section remains robust, although the inference becomes increasingly uncertain as the galaxy density drops or the map resolution coarsens beyond 40\,kpc.}
\label{fig:galaxy_selection}
\end{figure*}

The weak-lensing catalogue is defined by three key parameters: the lower magnitude cut to remove galaxies that are in front of the cluster, the upper magnitude cut to remove faint, unreliable galaxies, and the size of the galaxy. We optimise these cuts to maximise the shear inside 100\,kpc of the main halo (to make it as ``CDM''-like as possible). However, the combination of these may alter the final result. Here we test the impact of changing these parameters to verify this. The first two panels of the top row of Fig.~\ref{fig:galaxy_selection} show the impact of the upper magnitude and size cuts on the final inferred cross-section; our fiducial catalogue applies no lower magnitude cut, since the photometric-redshift cut already removes foreground galaxies. In each panel we also show the drop in galaxy density as we apply more stringent cuts, indicated by the labelled shaded regions. We find that in all cases the measurement is stable; however, as the galaxy density drops below 90\%, the signal-to-noise ratio decreases and, since there are fewer galaxies, the network is less sensitive to changes in the dark matter model. Changing these three parameters therefore does not change the final inferred cross-section, but the inference becomes increasingly uncertain, as expected given the loss of signal.

\subsubsection{Strong lensing cut}
The measurement of weak-lensing as it approaches the strong-lensing region becomes biased, as galaxy shapes are no longer well described by ellipses (they become arc-like through flexion) and their isophotes are distorted. We therefore cut all galaxies within this region. \citet{weakLensingInStrongRegion} showed that this region is surprisingly close to the strong lensing regime, with measurements still valid at 10\% beyond the Einstein radius. Here we make a very conservative cut of $\kappa<0.7$. We test both tightening and loosening this bound, and find that in both cases the measurement is not sensitive to these few galaxies that we find in the core of each halo.

\subsubsection{Map resolution}
In this work we chose a map resolution of 20\,kpc, but this could equally have been 40\,kpc or otherwise. To test the sensitivity of our result to this choice we re-bin the simulated and observed data. The first panel of the bottom row of Fig.~\ref{fig:galaxy_selection} shows the impact on the inferred cross-section. We find that the inferred cross-section is stable at resolutions finer than 40\,kpc. This is reassuring, as this is well above the numerical convergence scale of the simulations. However, as the pixel scale increases beyond 40\,kpc, the signal-to-noise ratio of our estimate drops, and we are unable to discern between SIDM and CDM.

\subsection{Model sensitivity}\label{sec:systematics}

\begin{figure*}
\centering
\includegraphics[width=\textwidth]{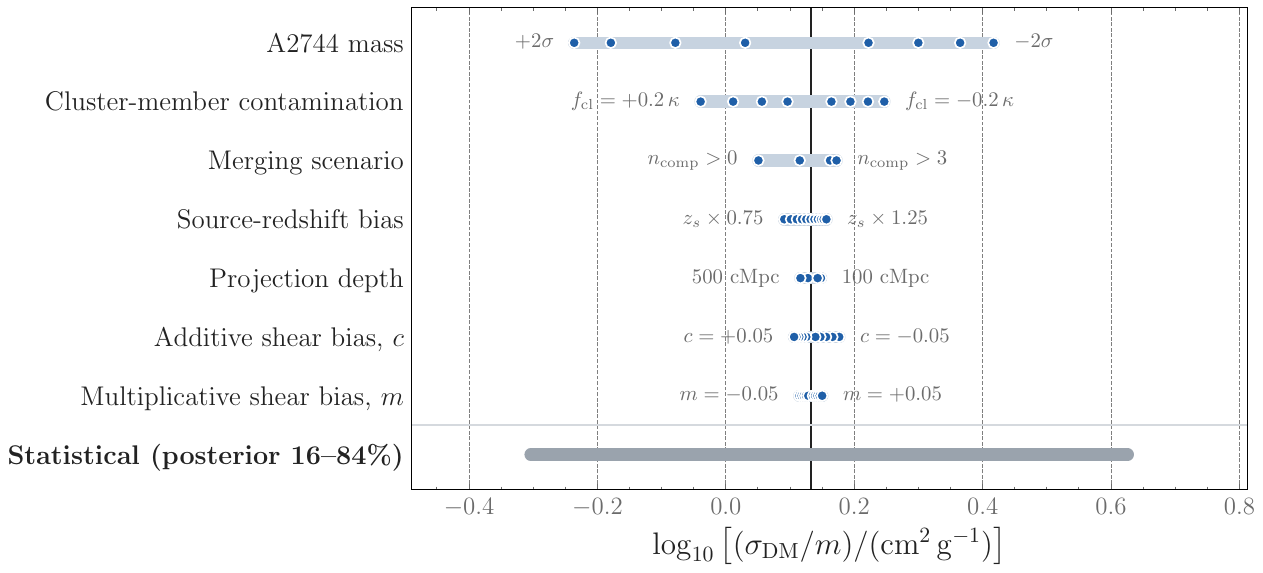}
\caption{Summary of all systematic tests carried out in this study. Each row shows the impact of a different systematic on the inferred dark matter cross-section. Each point shows how the maximum likelihood value shifts when forward modelling the systematic through the simulations. The vertical black line shows the fiducial value and the grey bar on the bottom line shows the statistical one-sigma confidence region. Each test is described in Sect.~\ref{sec:systematics}.}
\label{fig:summarised_sys}
\end{figure*}

In this section we explicitly study systematics that may exist in the data but are unknown. Fig.~\ref{fig:summarised_sys} summarises the results. Each row represents the impact of a given systematic on the inferred fiducial cross-section (given by the vertical black line). The bar at the bottom represents the statistical error on the cross-section.

\subsubsection{Mass dependence}
The model output depends on the mass of the galaxy cluster because the probability of two particles scattering depends on both the cross-section and the three-dimensional density of dark matter. As such, we must match the total mass in the field of the data with that of the simulated samples. We adopt the mass from J15 and its one-sigma error; however, any bias in this can lead to a bias in the inference. To test how sensitive we are to the choice of mass, we take the $2\sigma$ uncertainty window of the mass estimate and shift its centre to the lower $2\sigma$ limit. We then incrementally increase the shift in steps of $0.5\sigma$ and repeat the analysis. The first row of Fig.~\ref{fig:summarised_sys} shows that smaller masses tend to yield higher inferences on the cross-section. Since the J15 mass estimate is from strong-lensing (and the highest value amongst the studies), this represents a conservative choice.

\subsubsection{Cluster-member contamination}
The accidental inclusion of galaxies that are in A2744 rather than behind it contaminates the weak-lensing signal, diluting it in regions of high density, not baked into the simulations. Although we conservatively cut all galaxies with a photometric redshift of $z<0.45$, not all our galaxies have redshifts, and scatter and catastrophic failures can result in contamination. 
The bottom-middle panel of Fig.~\ref{fig:intrinsic_ell} shows the estimated leakage of cluster members. We therefore fit a linear function, $f_{\rm cl}=c\cdot\kappa$ to this, finding that $c=0.045\pm0.017$ and inject into the simulations ($\tilde{\gamma}=(1-c\kappa)\gamma$) to see the impact on this. We vary $c$ over $-0.2\le c\le0.2$, corresponding to $4.4$ times the measured value, and as the second row of Fig.~\ref{fig:summarised_sys} shows, even in the extreme case (shown as the dotted line in the middle-bottom panel of Fig.~\ref{fig:intrinsic_ell}), the error is well within the statistical posterior.

\subsubsection{Merging scenario}
As A2744 is a complex merger, and we have shown that the network is able to detect the scattered particles in merging clusters, our final inference could be biased if the selected simulated halos were relaxed. To test this, we identify the number of substructures in each galaxy cluster that have a mass ratio greater than 1/10 of the parent halo and test the impact of including only these clusters on the inferred cross-section. We include clusters with at least one to at least four components (with a fiducial value of two). As the third row of Fig.~\ref{fig:summarised_sys} shows, clusters with more merging components tend to have lower model outputs, thus increasing the final estimated cross-section. However, even in the extreme case where we include only clusters with at least four components, the discrepancy with CDM persists.

\subsubsection{Source redshift bias}
We use photometry to estimate the redshift distribution of galaxies. However, this may be inaccurate, since the galaxies that do not have redshifts may be smaller and thus shift the true source redshift higher (or lower). We therefore test the impact of a biased source redshift distribution on the inferred cross-section. The fourth row of Fig.~\ref{fig:summarised_sys} shows the resulting inferred cross-section for a given fractional bias from $-0.25$ ($-25\%$) to $+0.25$ ($+25\%$). We find that even a large systematic offset in the assumed redshift shifts the inferred cross-section by less than 10\% ($0.041$\,dex). This shows that the model outputs are only mildly sensitive to the source redshift distribution, in line with the findings of H24.

\subsubsection{Projection depth}
When creating the mass maps we project the simulations along the $z$-axis out to 5\,Mpc in each direction. This should account for all the correlated structure associated with the cluster. However, uncorrelated halos along the line of sight may contribute to an unresolved background that could mimic the evaporated halos. We therefore take the 1\,Gpc FLAMINGO fiducial run and project mass maps over increasingly large distances. We then propagate the change in the signal through to a final inferred cross-section. As shown in the fifth row of Fig.~\ref{fig:summarised_sys}, we find that even when projecting over 500\,cMpc, the impact on the inferred cross-section is insignificant (less than 4\%).

\subsubsection{Shape measurement}
The accurate measurement of the subtle signal of gravitational lensing is subject to many potential systematic errors, including the modelling of the PSF of the telescope. \citet{jwst_web_mass_map} showed that the level of systematic error in {\tt pyRRG} is $\sim0.02$ in shear, and here we show that B modes are at the sub-percent level (Sect.~\ref{sec:bmodes}). Nevertheless, we test the impact of both additive ($c$) and multiplicative ($m$) bias \citep[for more on how this is formalised, see][]{great10}. We individually add up to $\pm0.05$ in $m$ and $c$ bias to each component of shear and test the impact on the resulting outputs. The sixth and seventh rows of Fig.~\ref{fig:summarised_sys} show that for both additive and multiplicative bias the impact on the inferred cross-section is at most $\sim$10\%.

\subsubsection{Baryonic feedback}
In all dark matter studies the largest unknown is the role of the processes associated with galaxy formation, known as baryonic feedback. These processes can often mimic the signature of SIDM. H24 showed that machine learning was able to disentangle the impact of baryons from SIDM, in particular when including X-ray images. Here we choose not to include X-ray data, because this would add a new layer of complexity for the machine-learning algorithm to handle. Instead, we show that neither TNG-Cluster nor three different models of feedback in FLAMINGO change the prediction returned by the machine-learning model. Similarly, \citet{ml_goodness_of_fit} found that simulations with different baryonic feedback arranged themselves orthogonally in the latent space to simulations with differing cross-sections, even when only the total mass is included in the inference, demonstrating that machine learning is able to disentangle the two effects. Nevertheless, although the simulations empirically match observations in many of their derived properties, they do not represent the full scope of physics that could potentially alter the structure (for example magnetic fields). The same can be said for alternative dark matter models. Our study therefore represents a choice between CDM with many feedback scenarios \textit{or} SIDM. Within this scope, the analysis favours an SIDM cosmology for a physically motivated reason.

\section{Conclusions}\label{sec:conclusions}

Self-interacting dark matter represents a natural and promising model for what dark matter could be. Historically, the measurement of self-interactions has been limited to the study of the inner cores of galaxies and galaxy clusters. Here we have trained a deep learning algorithm to measure the self-interaction cross-section of dark matter in the galaxy cluster A2744 from JWST UNCOVER weak-lensing observations. Our main conclusions are as follows:
\begin{itemize}
    \item By training on two independent SIDM simulation suites, BAHAMAS-SIDM and DARKSKIES, with conditional domain adversarial adaptation, we obtain a network whose outputs are consistent across simulations, reducing the $\mathcal{A}$-distance between the two primary domains from 1.3 to $\mathcal{A}=0.16\pm0.13$.
    \item Four independent suites of CDM simulations (BAHAMAS, DARKSKIES, TNG-Cluster, and FLAMINGO) produce mutually consistent outputs, with an inter-simulation scatter ($\sigma_{\rm CDM}=0.013$) smaller than the intra-simulation scatter ($\langle{\sigma_{\rm i,CDM}}\rangle=0.020$).
    \item The observations of A2744 are inconsistent with CDM at $\nsigma\sigma$ (\discrep one-tailed) confidence, with the data preferring an SIDM cosmology. 
    \item Sensitivity maps show that the network derives its measurement from low-convergence regions around and in between the merging halos of A2744, seemingly detecting evidence for evaporated and stripped particles in the cluster. 
    \item Using a Gaussian process, we interpolate between simulations and infer a cross-section of \sidmvalue, consistent with a velocity-dependent SIDM model.
    \item The result is robust to the galaxy selection, map resolution, merging scenario, mass selection, projection depth, source-redshift bias, shape-measurement bias, and cluster-member contamination. However the measurement relies on an extrapolation above $\sidm=1$\cpg, therefore the upper error bar may be uncertain.
    \item The probability of SIDM is heavily mass dependent and differs between CDM and SIDM, and therefore represents a pathway to further disentangle the dark matter properties from numerical differences.
    \item A2744 represents a rare cluster and therefore the interpretation of the significance is difficult, despite it favouring an SIDM cosmology. The only way to test this is to carry out further tests on more, more regular, galaxy clusters.
\end{itemize}

This result does not rule out alternative dark matter models that could viably mimic the same signal, SIDM being only one of many alternatives. Moreover, A2744 is a complex, well-studied system that lends itself well to dark matter studies; to confirm this detection, a detailed analysis of many similar systems is required. This study represents the first application of deep learning to cluster-scale gravitational-lensing observations and establishes a scalable blueprint for future analyses of next-generation space-based datasets such as \textit{Euclid}.

\begin{acknowledgements}
This work was supported by the Swiss State Secretariat for Education, Research and Innovation (SERI) under contract number 521107294.
\end{acknowledgements}

\bibliographystyle{aa}
\bibliography{sn-bibliography}

\end{document}